\documentclass[sigconf,nonacm,screen,pbalance]{acmart}

\usepackage{xurl}
\usepackage{subcaption}
\usepackage{array}

\AtBeginDocument{}
\setcopyright{none}
\renewcommand\footnotetextcopyrightpermission[1]{}
\DeclareMathOperator*{\argmax}{arg\,max}

\begin{document}

\title[Learning to Walk Knowledge Graphs for Long-Document Retrieval]{Learning to Walk Knowledge Graphs\texorpdfstring{\\}{} for Long-Document Retrieval}

\author{Rahul Rampure}
\affiliation{\institution{University of Massachusetts Amherst}\city{Amherst}\state{MA}\country{USA}}
\email{rrampure@umass.edu}

\author{Adil Ashique}
\affiliation{\institution{University of Massachusetts Amherst}\city{Amherst}\state{MA}\country{USA}}
\email{aashique@umass.edu}

\author{Sameeksha Bhatia}
\affiliation{\institution{University of Massachusetts Amherst}\city{Amherst}\state{MA}\country{USA}}
\email{sameeksharaj@umass.edu}

\author{Anindya Das}
\affiliation{\institution{University of Massachusetts Amherst}\city{Amherst}\state{MA}\country{USA}}
\email{anindyadas@umass.edu}

\author{Rishabh Jain}
\affiliation{\institution{University of Massachusetts Amherst}\city{Amherst}\state{MA}\country{USA}}
\email{rkjain@umass.edu}
\renewcommand{\shortauthors}{Rampure, Ashique, Bhatia, Das, Jain}

\begin{abstract}
Answering questions over long documents often requires combining evidence distributed across multiple pages, tables, and
figures. Conventional dense retrieval partitions documents into chunks and ranks them independently based on their vector
similarity to the question. This approach overlooks conditional relevance, where a chunk with low similarity to the question may
become relevant in the context of other supporting evidence. We address this limitation by constructing a knowledge graph that
organizes chunks into topical groups and captures semantic relationships between them. Our research question is whether a
learned traversal policy over this graph can retrieve the evidence dense retrieval misses. We propose a recurrent cross-encoder
architecture that walks the graph, conditioning each step on the question and the path so far. On a public benchmark, our approach 
achieves 30\% higher recall than both dense retrieval and a graph-augmented retriever, indicating that learned traversal recovers 
conditionally relevant evidence missed by similarity-based retrieval.
\end{abstract}

\maketitle

\section{Introduction}
Retrieval-augmented generation~\cite{lewis2020rag} over long documents splits each document into chunks, such as text passages,
tables and figures, and passes the top-ranked chunks as context to a generator. Retrieval bounds answer quality, as incomplete or
noisy input can make the pipeline worse than a closed-book baseline~\cite{wang2026mkgragbench,cai2026crossmodalqa}. Dense retrieval~\cite{karpukhin2020dpr} scores each chunk independently by embedding similarity to the question and so cannot
model \emph{conditional relevance}, where a chunk is relevant only in the presence of other evidence, as is common when the answer
spans several pages or modalities~\cite{xiong2021mdr}.

Graph-based retrieval~\cite{Edge2024FromLT,gutierrez2024hipporag} addresses this with a knowledge graph $G=(E,R)$, which
groups chunks by shared topic into nodes called \emph{entities} ($E$) and connects them through free-text
\emph{relations} ($R$) that capture the semantic links between these groups, with a provenance map $\pi$ recording the chunks behind each entity and
relation. Given a question $q$, a retriever over such a graph~\cite{peng2024graphrag} selects \emph{seed} entities by similarity search over
entity and relation embeddings, expands the graph from these seeds one \emph{hop} at a time, where a hop follows a relation to a
neighbouring entity, and maps the visited entities and relations to chunks through $\pi$.
These hops are typically chosen structurally, following every relation up to a fixed depth or propagating scores along edges,
without conditioning each hop on $q$. The expansion thus admits chunks that merely neighbour a seed, which crowd evidence out of the top $k$, and does not explicitly target distant
evidence, limiting multi-hop recall. LLM-guided traversal~\cite{wang2024kgp} conditions each hop on $q$ but costs an LLM
call per hop. Whether a lightweight learned model can make hop selection question-aware remains open.

We investigate whether learned, question-conditioned traversal recovers conditionally relevant chunks with higher recall than both dense retrieval and structural expansion. We evaluate different retrieval systems on long multi-page documents from nine domains with chunk-level evidence
annotations~\cite{li2026topographrag}, starting with dense retrieval, whose recall remains low. We then test whether expanding retrieval through graph relationships can address this limitation using
LightRAG~\cite{guo-etal-2025-lightrag}, a widely used graph-based retriever, and find that structural expansion alone does not
improve over the dense baseline.

We therefore propose a model that learns to walk the graph for a question $q$. A recurrent network encodes
the path taken so far, and a cross-encoder scores each candidate hop against $q$ in the
context of that path. The model is trained with targets that grade every hop by how much closer it brings the walk to evidence not yet
covered. Our model retrieves more of the annotated evidence than both baselines at every cutoff, improving recall by up to 36\%
over LightRAG and 31\% over dense retrieval.

\begin{figure*}[t]
  \centering
  \includegraphics[width=0.92\textwidth,page=1]{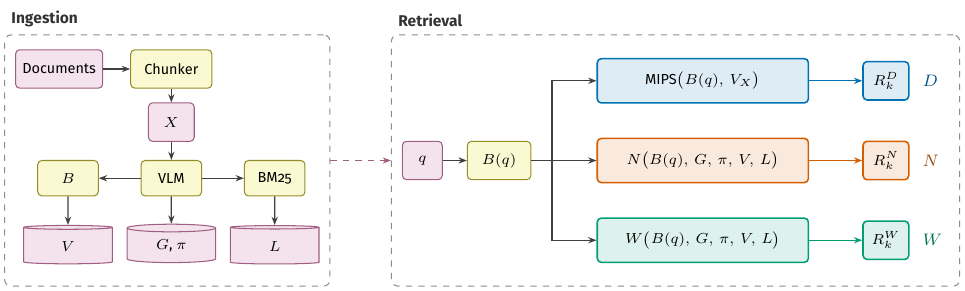}
  \caption{Ingestion and evaluation setup.}%
  \Description{Top: three parallel lanes from the question q. Lane D embeds q with B and takes the top-k chunks by cosine. Lane N finds
  seeds, expands every relation of each seed, collects their chunks and merges them. Lane W finds seeds, runs the learned walk scored
  by the cross-encoder C, collects the chunks of the walk and ranks them by RRF\@. Bottom: documents go through a chunker into chunks,
  which the bi-encoder B embeds and a VLM turns into the graph G and provenance pi; this shared index feeds all three lanes.}%
  \label{fig:pipeline}
\end{figure*}

\section{Related work}
Graph-augmented retrieval systems differ mainly in how they construct and traverse graphs~\cite{peng2024graphrag} and are
mostly evaluated on end-to-end answer quality rather than retrieval quality itself. GraphRAG~\cite{Edge2024FromLT} summarizes communities of an LLM-extracted entity
graph and answers local questions from an entity's neighbourhood. LightRAG~\cite{guo-etal-2025-lightrag} matches low-level keywords from the question to
entities and high-level keywords to relations, then gathers their one-hop neighbours. HippoRAG~\cite{gutierrez2024hipporag} runs
Personalized PageRank seeded with the question's entities and ranks passages by the resulting scores, while
MegaRAG~\cite{hsiao-etal-2026-megarag} incorporates visual content into graph construction for multimodal documents. These
approaches exploit graph structure for retrieval but do not explicitly learn which hops to follow given a question and the path
traversed so far. Question answering over curated knowledge graphs such as Freebase~\cite{freebase} and Wikidata~\cite{wikidata}, on the other hand,
treats retrieval as path finding over a fixed schema of relation types. 
\mbox{Think-on-Graph}~\cite{tog} uses an LLM to perform beam
search over such graphs, selecting candidate hops at each step. Planner-based methods such as RoG~\cite{luo2024rog} instead
plan a relation path and ground it on Freebase's predefined relation types. DeepPath~\cite{xiong2017deeppath} and
MINERVA~\cite{das2018minerva} learn graph traversal through reinforcement learning, training agents to navigate from a question
entity towards the answer. Asai et al.~\cite{asai2020learning} extend the idea of learned traversal to text retrieval, using a
recurrent cross-encoder to retrieve reasoning paths over Wikipedia's hyperlink graph. These approaches, however, use schema relations or hyperlinks as edges in the graph. In contrast, our document graph contains free-text relations
and requires retrieving source chunks associated with its nodes through the provenance map $\pi$. KGP~\cite{wang2024kgp} traverses document graphs but delegates each decision to a prompted LLM\@.
We investigate whether traversal over document graphs can instead be guided by a learned policy.

\section{Problem statement}\label{sec:problem}
Let a document be split into a set of chunks $X$. Indexing builds the graph $G=(E,R)$, where each relation $r=(e_1,\rho,e_2)\in R$
joins two entities with a free-text label $\rho$, together with embeddings of chunks, entities and relations and the provenance map
$\pi:E\cup R\to 2^{X}$. A question $q$ comes with a gold set $g(q)\subseteq X$ of the chunks that contain its evidence, though the graph need not cite
all of them. Some chunks are cited by no entity or relation, and a walk over the graph cannot recover them. Given
$(q,G,X,\pi)$, a retriever outputs a ranked list $R_k(q)$ of $k$ chunks, and the goal is for $R_k(q)$ to cover $g(q)$, measured by recall@$k$ averaged over questions, where
\begin{equation}\label{eq:recall}
  \mathrm{recall@}k(q)=\frac{|R_k(q)\cap g(q)|}{|g(q)|}
\end{equation}
is the fraction of the gold chunks of $q$ that appear among its top $k$ retrieved chunks.

Dense retrieval ranks all of $X$ by similarity to $q$, giving $R_k^{D}(q)$. A structural graph retriever such as LightRAG~\cite{guo-etal-2025-lightrag} selects seeds $S_q\subseteq E$, expands them
through the graph without regard to $q$ into a set $N(S_q)$ of entities and relations, and ranks the chunks in $\pi(N(S_q))$, giving $R_k^{N}(q)$, where $\pi$ of a set is the union of its members' chunks. We replace $N(S_q)$ with the set $W(S_q,q)$ of entities and relations accepted by a walk from $S_q$ conditioned on $q$,
and rank the chunks in $\pi(W(S_q,q))$, giving $R_k^{W}(q)$.
We evaluate whether, at a fixed $k$, the walk's list $R_k^{W}$ achieves higher recall@$k$ than both
$R_k^{D}$ and $R_k^{N}$.

\section{Proposed approach}\label{sec:approach}
We start from a corpus of long documents and a set of questions whose evidence is annotated at the chunk level, as
in~\cite{li2026topographrag}. Each document is
split into chunks by a common ingestion pipeline, so that all systems share the same chunk set $X$. A vision-language model (VLM) converts each chunk, including tables and figures, into a text description, giving $T_X$. From
these texts it then extracts the graph $G=(E,R)$ with its provenance map $\pi$, describing each entity and relation in text.
Descriptions of the same entity or relation from different chunks are merged, giving $T_E$ and $T_R$. A bi-encoder $B$ embeds these
texts separately into $V_X=B(T_X)$, $V_E=B(T_E)$ and $V_R=B(T_R)$, which we refer to together as $V$. BM25~\cite{robertson2009bm25} indexes $L_X$ and $L_E$ are built over $T_X$ and $T_E$, which we refer to
together as $L$. Given $q$, dense retrieval
returns $R_k^{D}$ by maximum inner product search, $\mathrm{MIPS}(B(q),V_X)$. A graph baseline $N$ and our walk $W$ have access to the
same $B(q)$, $G$, $\pi$, $V$ and $L$, and produce $R_k^{N}$ and $R_k^{W}$, so they differ in how they traverse the graph. Figure~\ref{fig:pipeline} shows the ingestion and
evaluation setup.

\begin{figure*}[t]
  \centering
  \begin{minipage}[b]{215pt}
    \centering
    \includegraphics[scale=0.86,page=4]{figures/report_figures.pdf}
    \caption{Walker model.}\label{fig:step}
  \end{minipage}\hfill
  \begin{minipage}[b]{278pt}
    \centering
    \includegraphics[scale=0.86,page=5]{figures/report_figures.pdf}
    \caption{Beam walk and ranking.}\label{fig:walk}
  \end{minipage}
  \Description{Left: the walker model. The question and each hop text go through C to give z_a, the head picks a* from z_a, the
  stop vector z_{a_0} and the state h_t, and the RNN combines h_t with z_{a*} to give h_{t+1}, looping back. Right: an illustrative
  walk from a seed. At h_0 and h_1 the selected hop has the longest probability bar and the walk moves to v_1 and then v_2. At h_2 the
  stop candidate a_0 has the longest bar, so a* = a_0 and the walk stops.}
\end{figure*}

We now describe our model $W$, the main contribution of this work, which retrieves evidence by walking $G$ from a
small set of seed entities $S_q$ with a learned recurrent walker, trains it with graded hop targets, and ranks the
chunks it reaches with its own walk score. To select $S_q$, we
rank entities by $\mathrm{MIPS}(B(q),V_E)$ and by BM25 in $L_E$, fuse the two rankings with reciprocal rank fusion
(RRF)~\cite{cormack2009rrf}, and keep the top three. From an entity $u$, each \emph{hop} $a$ follows a relation $r\in R$ to a neighbouring entity $v$ and is represented by the
concatenation of the texts $T_r$ and $T_v$, which we refer to as the hop text $T_a$.
We write $\pi(a)=\pi(r)\cup\pi(v)$ for the union of the source chunks cited by the relation $r$ and the destination entity $v$.

Our model $W$ follows the recurrent retriever of Asai et al.~\cite{asai2020learning} and consists of three components
(Figure~\ref{fig:step}). At the current entity $u$, it considers the set $\mathcal{A}=\{a_0,a_1,\dots,a_n\}$ of $n+1$ \emph{hop} candidates,
where $a_1,\dots,a_n$ are the \emph{hops} leaving $u$ and $a_0$ is a stop candidate. The cross-encoder $C$ takes $q$ and a hop text
$T_a$ and returns the hop embedding
\begin{equation}\label{eq:c}
  z_a=C(q,T_a),
\end{equation}
while the stop candidate $a_0$ is represented by a learned stop vector $z_{a_0}$. The hop head $H$ takes every candidate embedding
$z_a$, $a\in\mathcal{A}$, together with the recurrent state $h_t$ that summarizes the $t$ hops taken so far, and returns
the probability of each candidate and the selected hop
\begin{equation}\label{eq:h}
\begin{aligned}
  P(a\mid h_t)&=H(z_a,h_t)=\sigma(z_a^{\top}h_t+b),\\
  a^\ast&=\argmax_{a\in\mathcal{A}}P(a\mid h_t),
\end{aligned}
\end{equation}
where $\sigma$ is the sigmoid and $b$ a learned bias. The walk stops when $a^\ast=a_0$. Otherwise, the recurrent network
$\mathrm{RNN}$ takes $h_t$ and the embedding $z_{a^\ast}$ of the selected hop and returns the next state
\begin{equation}\label{eq:rnn}
  h_{t+1}=\mathrm{RNN}(h_t,z_{a^\ast})=\gamma\,\mathrm{norm}\big(W_h[h_t;\,z_{a^\ast}]\big),
\end{equation}
where $\mathrm{norm}$ is $\ell_2$ normalization, $W_h$ and $\gamma$ are learned, and the walk starts from $h_{\mathrm{start}}=\gamma\,\mathrm{norm}(s)$ 
for a learned vector $s$. For each seed $S_{q,i}$, we apply Equation~\eqref{eq:c} to its entity text $T_{S_{q,i}}$ in place of a hop text, giving $z_{S_{q,i}}$, score it with
Equation~\eqref{eq:h} to get $P(S_{q,i}\mid h_{\mathrm{start}})$, and update $h_{\mathrm{start}}$ with Equation~\eqref{eq:rnn} to
obtain $h_0$, the state after visiting the seed, against which the first hops are scored.

We represent a walk of $t$ hops from seed $S_{q,i}\in S_q$ as $w_t=(S_{q,i},a^{(1)},\ldots,a^{(t)})$, where $a^{(j)}$
is the $j$-th hop taken. It begins at $w_0=(S_{q,i})$ and ends when $a^\ast=a_0$ or when no hop is available ($n=0$). Each walk
carries a chunk pool $\mathcal P(w_t)$ of the chunks cited by its visited entities and relations, starting from
$\mathcal P(w_0)=\pi(S_{q,i})$ at the seed.

For each seed $S_{q,i}$, we run a beam search of width three (Figure~\ref{fig:walk}). The beam $\mathcal{B}^{(i)}_t$ holds at most
three walks of $t$ hops, starting from $\mathcal{B}^{(i)}_0=\{w_0\}$ with $\mathrm{score}(w_0)=1$. Each walk in the beam that has
not stopped is extended by every unvisited hop $a_j$, with $\mathrm{score}(w_{t+1})=\mathrm{score}(w_t)\,P(a_j\mid h_t)$, and the
three highest-scoring extensions form $\mathcal{B}^{(i)}_{t+1}$, until the beam is empty. Each kept extension adds the chunks of its
new hop to its pool, $\mathcal{P}(w_{t+1})=\mathcal{P}(w_t)\cup\pi(a_j)$. The pool $\mathcal{P}_q^{(i)}$ of seed $S_{q,i}$ is the
union of the pools of all walks its beam kept, and the global pool is $\mathcal{P}_q=\bigcup_i\mathcal{P}_q^{(i)}$.

The pool usually holds more than $k$ chunks, so we rank it with three complementary signals, each of which orders
$\mathcal{P}_q$ into a ranked list (Figure~\ref{fig:walk}). The first list, $\rho_V$,
orders the chunks by the inner product of their vectors in $V_X$ with $B(q)$, i.e.\ by semantic similarity to the question. 
The second, $\rho_L$, orders them by their BM25 score for $q$ in $L_X$, which rewards exact matches of names, numbers and
table labels that embeddings tend to blur. The third, $\rho_\omega$, uses what the walk learned about the question. Each hop $a$ the
walk takes shares its probability $P(a\mid h_t)$ equally among the chunks in $\pi(a)$, each seed does the same with
$P(S_{q,i}\mid h_{\mathrm{start}})$ over $\pi(S_{q,i})$, and a chunk $c$ accumulates the walk score
\begin{equation}\label{eq:omega}
  \omega(c)=\sum_{a:\,c\in\pi(a)}\frac{P(a\mid h_t)}{|\pi(a)|},
\end{equation}
summed over the seeds and hops whose chunks include $c$. A chunk thus ranks high in $\rho_\omega$ when cited by high-probability hops with few chunks, since each hop
splits its probability evenly over $\pi(a)$, so a hop citing many chunks gives each only a small share. We merge the three lists with RRF~\cite{cormack2009rrf}, and the top $k$
chunks of $\mathrm{RRF}(\rho_V,\rho_L,\rho_\omega)$ form $R_k^{W}(q)$.

We train $W$ with supervision, using documents processed by the pipeline of Figure~\ref{fig:pipeline} and questions whose evidence
is annotated at the chunk level, where the gold set $g(q)\subseteq X$ of a question $q$ contains every chunk that holds part of the
evidence. Each training point is a walk for one question, and we generate $n_w$ such walks per question in every epoch. Each walk is
teacher-forced, so it is driven by a teacher that knows $g(q)$ rather than by the model's own choices, and the recurrent state $h_t$
always describes a path that leads towards the evidence.

\begin{figure}[t]
  \centering
  \includegraphics[width=\columnwidth,page=6]{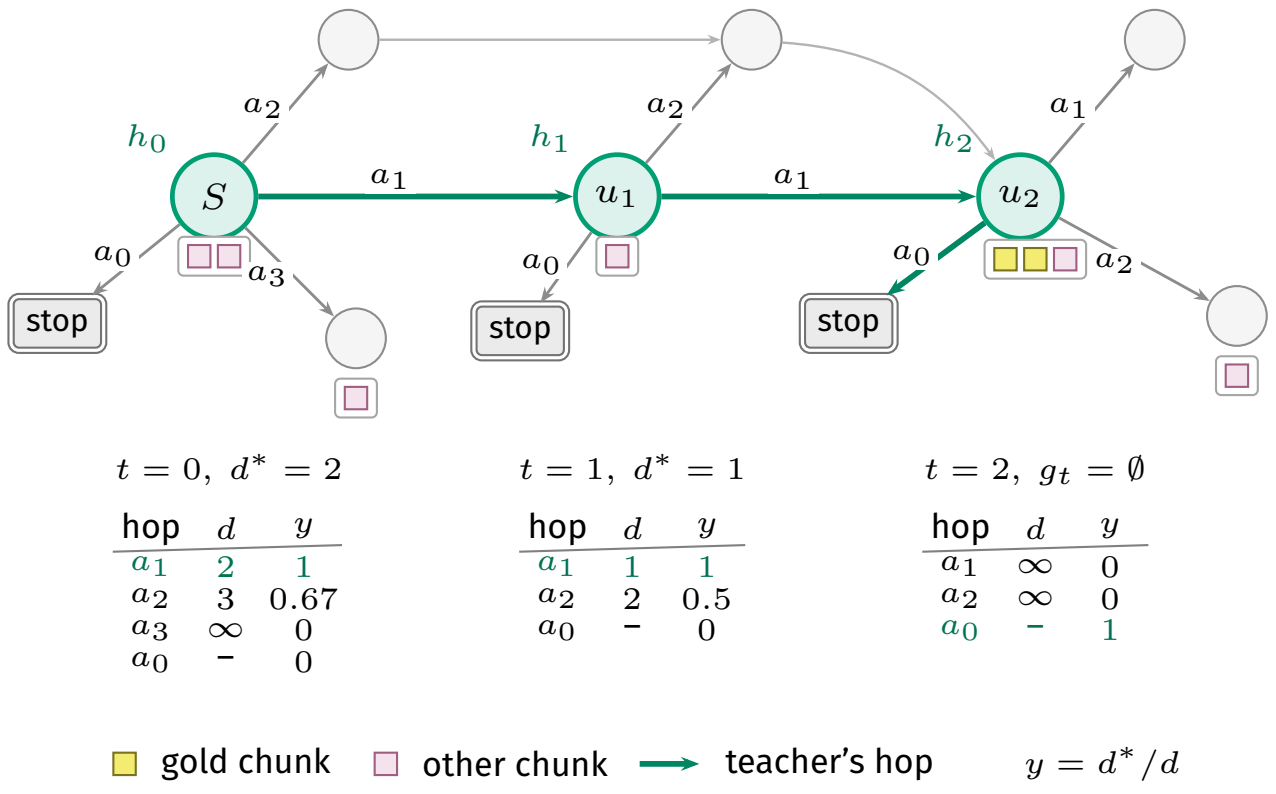}
  \caption{Graded training targets.}%
  \Description{A teacher walk from seed S through u_1 and u_2, where u_2 cites the two gold chunks. At t=0 no hop reaches gold
  directly, so d*=2. The hop a_1 to u_1 needs two hops (d=2, y=1), a_2 reaches u_2 by a longer route (d=3, y=0.67), a_3 is a dead
  end (y=0) and the stop candidate gets y=0. At t=1, a_1 reaches the gold of u_2 directly (d=1, y=1) and a_2 needs two hops
  (y=0.5). At t=2 all gold is covered, so every hop gets y=0 and the stop candidate gets y=1.}%
  \label{fig:train}
\end{figure}

Supervision takes the form of a target $y(a)\in[0,1]$ for every hop candidate $a$, which grades how useful $a$ is for reaching the
evidence. Let $g_t\subseteq g(q)$ be the gold chunks the walk has not yet covered, and let $d(a)$ be the number of hops the walk
needs, counting $a$ itself, to reach a hop whose chunks contain an element of $g_t$, so that $d(a)=1$ when $\pi(a)$ itself contains
uncovered gold, $d(a)=2$ when the next hop does, and $d(a)=\infty$ when no uncovered gold can be reached through $a$
(Figure~\ref{fig:train}). With $d^\ast=\min_a d(a)$ the distance of the best hop, the graded target is
\begin{equation}\label{eq:target}
  y(a)=\frac{d^\ast}{d(a)},
\end{equation}
which is $1$ for the best hops, smaller for hops that need more steps, and $0$ for hops that cannot reach the evidence, while the
stop candidate receives $y(a_0)=1$ when no uncovered gold is reachable and $0$ otherwise.

For each question, we take the seeds returned by the hybrid seed search and generate, from each sampled seed, a path that covers the
gold evidence. At every state of the path, each hop candidate is graded with its target $y(a)$, and the teacher follows the hop with
the smallest $d(a)$, so the generated path is a shortest route through the graph to the remaining gold. That hop is the positive of
the state, while the other hop candidates serve as negatives, with smaller targets when they reach the gold only by a longer route
and $0$ when they cannot reach it at all. The path ends once no uncovered gold is reachable, and at that point the stop candidate
$a_0$ receives target $1$.

We minimize the binary cross-entropy between $P(a\mid h_t)$ and $y(a)$, averaged over all hop candidates and states,
\begin{equation}\label{eq:loss}
  \mathcal{L}=-\frac{1}{M}\sum_t\sum_{a\in\mathcal{A}}\big[y(a)\log p_a+\big(1-y(a)\big)\log(1-p_a)\big],
\end{equation}
where $p_a=P(a\mid h_t)$ and $M$ is the number of candidates over all states of the walk.
We minimize $\mathcal{L}$ over all parameters of $W$, so the cross-encoder $C$ is fine-tuned jointly with the RNN and the hop
head $H$, and both learn from the same graded targets. Unlike binary labels, the graded target also rewards hops towards
evidence, gives negatives at every state and ignores walk depth. All three result lists, $R_k^{D}$, $R_k^{N}$ and $R_k^{W}$, are thus computed from the same
shared index of Figure~\ref{fig:pipeline}, so they can be evaluated on equal footing, as we do in Section~\ref{sec:setup}.

\section{Experiments}\label{sec:setup}

\paragraph{Dataset.} We evaluate on a dataset derived from a recent benchmark for graph-based retrieval~\cite{li2026topographrag},
which contains about 200 long documents spanning many domains and more than 2,000 questions. The questions require different
depths of reasoning, and their evidence is often spread over chunks from many parts of a document. Every question comes with
chunk-level evidence annotations, so its gold set $g(q)$ lists every chunk needed to answer it, wherever that chunk lies in the
document, which is exactly the setting of Section~\ref{sec:problem}. We use half of the documents and their questions to train $W$
and the other half to test all three systems.

\paragraph{Evaluation.} Following the benchmark's protocol, which builds one graph per document, we index every document on its
own, so each test document has its own chunks $X$, graph $G$, vectors $V$ and BM25 indexes $L$, and a question is answered only from
the index of its document. We report recall@$k$ for $k\in\{3,5,10,15,20\}$, averaged over all test questions.
Since every question comes with its gold chunks, recall measures directly how much of the evidence a system returns. We take LightRAG~\cite{guo-etal-2025-lightrag} as $N$ and dense retrieval as $D$.
All three systems answer the same test questions from the same per-document index of Figure~\ref{fig:pipeline}, and each returns at most $k$ chunks, so the comparison isolates how they retrieve. They still differ in two ways.
First, only $W$ is trained, on the training documents and their gold sets, while $N$ and $D$ use no training data, and since the
split is by document, no test document or its evidence is seen during training. Second, the models differ in size, as $D$ uses only
the 0.6B embedder, $N$ adds the 4B LLM that extracts its query keywords, and $W$ adds a walker of about 150M parameters, so during
inference $W$ uses a much smaller model than $N$. Besides the averages over questions, we also average recall@5 within each test document
and compare the per-document gain of $W$ over $N$ and over $D$, which shows whether the gain holds across
documents or comes from only a few of them.

\begin{figure*}[t]
  \centering
  \begin{minipage}[b]{0.48\textwidth}
    \centering
    \includegraphics[page=8]{figures/report_figures.pdf}
    \caption{Recall@10, question share above bars.}
    \Description{Grouped bars of recall@10 for N, D and W by the number of gold chunks per question (1 to 5+), with the share of questions in each group. W is highest in every group.}%
    \label{fig:bars}
  \end{minipage}\hfill
  \begin{minipage}[b]{0.48\textwidth}
    \centering
    \includegraphics[page=7]{figures/report_figures.pdf}
    \caption{Per-document gain of $W$.}
    \Description{Histogram of the per-document recall@5 gain of W over N and over D, as a percentage of test documents. Documents with no change are omitted.}%
    \label{fig:gain}
  \end{minipage}
\end{figure*}

\begin{table}[b]
  \caption{Recall@$k$ on the test documents.}\label{tab:recall}
  \begin{tabular}{lccccc}
    \toprule
    $k$ & $N$ & $D$ & $W$ & $W$ vs $N$ & $W$ vs $D$\\
    \midrule
    3 & 0.410 & 0.424 & \textbf{0.558} & +35.9\% & +31.5\%\\
    5 & 0.500 & 0.512 & \textbf{0.657} & +31.3\% & +28.3\%\\
    10 & 0.633 & 0.645 & \textbf{0.763} & +20.6\% & +18.4\%\\
    15 & 0.692 & 0.703 & \textbf{0.808} & +16.6\% & +14.8\%\\
    20 & 0.733 & 0.739 & \textbf{0.829} & +13.1\% & +12.1\%\\
    \bottomrule
  \end{tabular}
\end{table}

\paragraph{Setup.} All models run on a single 12~GB GPU\@. We split each document into chunks with a common layout-based chunker,
and the vision-language model Qwen3.5-4B~\cite{qwen3.5} builds the graph by extracting from each chunk its entities and relations % chktex 8
together with their texts, from which the hop texts $T_a$ are formed. We use Qwen3-Embedding-0.6B~\cite{qwen3embedding} as $B$,
ModernBERT~\cite{warner2024modernbert,zhang2024mgte} as $C$, and bm25s~\cite{lu2024bm25s} for BM25. We train $W$ with
AdamW~\cite{loshchilov2019adamw}, with a learning rate of $3\times10^{-5}$ for $C$ and $10^{-3}$ for the other parameters, on
batches of 4 training walks with $n_w=2$ walks per question, for 5 epochs that take about one hour in total. Following popular
defaults for beam width~\cite{tog}, we use a beam of width three, and each walk starts from three seeds. We release three
repositories. The model repository \url{https://huggingface.co/CascadingRadium/parallax-walker} holds $W$ as a single
checkpoint with $C$, the RNN and $H$. The system repository \url{https://github.com/CascadingRadium/Parallax} serves
$D$, $N$ and $W$ through one retrieval service. The dataset repository
\url{https://huggingface.co/datasets/CascadingRadium/parallax-bench} holds the indexed documents, the split and the
scripts that train $W$ and reproduce every result in this paper.

\paragraph{Baselines.} The dense baseline $D$ returns the top $k$ chunks of $\mathrm{MIPS}(B(q),V_X)$. The graph baseline $N$ is
LightRAG in its default mix mode, which extracts keywords from $q$ with the LLM, retrieves 40 entity and 40 relation seeds, expands
each seed by one hop without regard to $q$, and merges the resulting chunks with dense results. These two baselines match our
research question. $N$ is the question-blind expansion that $W$ replaces, so comparing against it measures what a learned walk adds
over fixed expansion, while $D$ ignores the graph entirely, so comparing against it shows whether walking the graph helps at all.

\paragraph{Results.} The benchmark~\cite{li2026topographrag} scores systems with RAGAs~\cite{es2024ragas}, whose metrics are
judged by an LLM, whereas our objective is to measure retrieval directly against the annotated gold chunks. We therefore ran all
three systems ourselves through the same deployed retrieval service, and all scores below are ours, with none taken from prior
work. Table~\ref{tab:recall} compares them on all questions of the test documents.

$W$ gives the best recall at every cutoff, improving it by up to 36\% over $N$ and
31\% over $D$. The two baselines score almost the same, which shows that the question-blind expansion used by $N$ adds
little over plain dense retrieval on this dataset. Figure~\ref{fig:gain} shows that the gain of $W$ is not driven by a few
documents, since averaged within each document $W$ improves recall@5 on about 75\% of the test documents over both $N$ and $D$. Figure~\ref{fig:bars} breaks recall@10 down by the number of gold chunks a
question needs, and $W$ leads in every group.

\paragraph{Analysis.} The results in Table~\ref{tab:recall} confirm that question-blind expansion, which adds all neighbours of the seed entities without
considering the question, does not capture conditional relevance. With many seeds, these neighbours cover a large part of the
document, and the expansion then picks chunks from them by embedding similarity to the question, the same score that dense
retrieval uses. The graph therefore contributes mostly the chunks that dense retrieval already ranks highest, so graph-based retrieval with such expansion largely collapses into dense retrieval and both miss chunks with low similarity to the question. Our walker instead
conditions every hop on the path so far. Its recurrent state summarises the hops already taken, so each candidate hop is scored
against the question given the evidence already reached, and a chunk with low similarity to the question can still be reached
through a relation from an entity that matches it. The graded targets reward hops that move closer to uncovered evidence, so the
walk reaches evidence several hops from the seeds, while the stop candidate learns to end the walk once no uncovered evidence is
reachable, so chunks that merely neighbour a seed stay out of the pool. The pool therefore stays small, and the fused ranking
scores it with the walk itself alongside embedding and lexical similarity, which raises recall.

Figure~\ref{fig:gain} shows that a baseline matches or beats $W$ on about a quarter of the documents, and these
failures trace back to the graph, which a
4B vision-language model extracts. Many chunks, mostly headers, captions and images with little text, are cited by no
entity or relation, so no walk can reach them while dense retrieval still can. The graph also contains hub entities with hundreds
of relations, and a walk through a hub floods the pool with loosely related chunks, which pushes gold chunks out of the top $k$,
mostly images and tables whose text scores low under every ranking signal. A larger extraction model would likely produce a more
complete graph with fewer hubs and reduce both failure modes.

\section{Conclusion}
Dense retrieval scores each chunk independently and so cannot model conditional relevance, and graph-augmented retrieval does not
fix this when it expands the graph without considering the question. On long documents from nine domains with chunk-level
evidence, a graph-augmented retriever with such question-blind expansion stays within about 3\% of dense retrieval in recall. We asked
whether a lightweight learned model can make hop selection question-aware, and proposed a walker that encodes the path with a
recurrent network, scores each candidate hop against the question with a cross-encoder, and learns when to stop from graded
targets that reward hops towards uncovered evidence. On the test documents, the walker improves recall by up to 36\% over the graph-augmented retriever
and 31\% over dense retrieval, and does better on about 75\% of the documents. Its remaining failures stem from a graph extracted by a small vision-language model, which leaves many chunks unreachable
and creates hub entities that crowd the candidate pool, so better graph extraction is the most direct way to improve it further.

\hbadness=2500 % two slightly loose lines in the reference list
\bibliographystyle{ACM-Reference-Format}
\bibliography{refs}

\end{document}